\documentclass[aps,prb,reprint,amsmath,amssymb,superscriptaddress,longbibliography,nofootinbib,floatfix]{revtex4-2}
\usepackage[T1]{fontenc}
\usepackage{lmodern,graphicx,microtype}
\usepackage{xcolor}
\definecolor{inkblue}{HTML}{225776}
\usepackage[unicode,colorlinks=true,allcolors=magenta,bookmarksnumbered]{hyperref}
\usepackage{bookmark}
\newcommand{\Z}{\mathbb Z}
\newcommand{\U}{\mathrm U(1)}

\newcommand{\ket}[1]{\lvert #1\rangle}
\begin{document}
\title{Lieb–Schultz–Mattis Anomalies in Aperiodic Systems: Gauging Obstructions and Renormalization}
\author{Yixin Ma}
\affiliation{Beijing National Laboratory for Condensed Matter Physics, Institute of Physics, Chinese Academy of Sciences, Beijing 100190, China}
\author{Peiyao Liu}
\affiliation{Beijing National Laboratory for Condensed Matter Physics, Institute of Physics, Chinese Academy of Sciences, Beijing 100190, China}
\affiliation{School of Physical Sciences, University of Chinese Academy of Sciences, Beijing 101408, China}
\author{Xiao-Qi Sun}\email{xqsun@iphy.ac.cn}
\affiliation{Beijing National Laboratory for Condensed Matter Physics, Institute of Physics, Chinese Academy of Sciences, Beijing 100190, China}
\begin{abstract}
Lieb-Schultz-Mattis (LSM) anomalies can be understood as a kinematic obstruction to gauging while respecting the lattice symmetry. In aperiodic lattices, it is natural to generalize lattice symmetries to (weak) pattern equivariance. Here we consider spin systems with an on-site finite unitary symmetry $G$, where each spin carries a projective representation on a tile of an aperiodic lattice. We demonstrate that the gauging obstruction is classified by a pattern equivariant cohomology. This leads to a classification of LSM anomalies through pattern equivariant cohomology of $H_{\text{PE}}^d(T,H^2(G,U(1)))$ in $d$-spatial dimensions. We further prove that in one dimension, such a gauging obstruction requires a $G$-invariant weakly pattern-equivariant ground state to be gapless or degenerate. When the aperiodic lattice is generated by a general class of substitution rules, we develop a real-space renormalization method such that the classification is obtained by the fixed-points or limit cycles under coarse-graining.
\end{abstract}
\maketitle

\section{Introduction}\label{sec:intro}
The Lieb–Schultz–Mattis (LSM) theorem and its generalizations~\cite{Lieb_1961,Affleck_1986,Oshikawa_2000,Hastings_2004} relate the low-energy properties of quantum many-body systems to the microscopic realization of their symmetries. In a quantum magnet, for example, a nontrivial projective representation of an internal symmetry per unit cell rules out a symmetric, gapped, short-range-entangled ground state~\cite{ChenGuWen_2011,Po_2017,Else_2020,Ogata_2021}. The underlying LSM anomaly~\cite{Cho_2017,ChengSeiberg_2023,ZouCheng_2026} also admits a purely kinematic interpretation as an obstruction to gauging the internal symmetry while preserving lattice translations~\cite{Seifnashri_2024}. In a crystal, translation symmetry requires the same local Gauss laws to repeat from one unit cell to the next. An aperiodic tiling has no repeating unit cell, yet identical patches can recur at widely separated locations~\cite{Baake_2013}. This recurrence naturally motivates the requirement that the local Gauss laws at two sites agree to arbitrary accuracy whenever their surroundings match over a sufficiently large region. This is the principle of weak pattern equivariance (WPE)~\cite{Kellendonk_2003,Kellendonk_2008}, which we introduced to quantum many-body states in a companion paper to prove filling constraints in aperiodic chains with $U(1)$ symmetry~\cite{LiuMaSun_2026}. For related constraints on the average charge density in quasicrystals, see Ref.~\cite{Else_2021}.

Here we ask under what conditions a finite unitary symmetry group $G$ can be gauged in this way. In our construction, the two ends of each gauge link carry opposite projective charges. At each site, the charges contributed by the incident links must cancel the projective charge of the spin. We show that on a $d$-dimensional tiling $T$, the obstruction to achieving this cancellation by a local pattern rule is classified by the pattern-equivariant cohomology group~\cite{Sadun_PE} $H_{\mathrm{PE}}^d(T,H^2(G,U(1)))$. In one dimension, we prove that a nonzero obstruction requires a $G$-invariant WPE ground state to be either gapless or degenerate. The key observation is that in such a state the projective class of a half-chain is determined by a finite neighborhood of the cut. These classes supply precisely the link charges required by the Gauss law. For a class of substitution tilings, we further show how to compute the anomaly index by tracking the flow of projective charges to fixed points or limit cycles under real-space renormalization.

\section{Physical Setup}\label{sec:patterns}
We consider an aperiodic system on a tiling $T$ formed by different types of tiles, each of which is labeled by a letter from a finite alphabet. We place spins on the center of each tile and we will use $i,j,k,...$ to label the sites. To facilitate a gauging procedure, we also introduce auxiliary sites on the links between them and these are labeled as $\alpha,\beta,\gamma,...$. We write $P_R(j)$ for the patch of radius $R$ around $j$, considered up to translation. We call a function $j\mapsto f(j)$ defined on the sites of the tiling weakly pattern equivariant (WPE) if for every $ \epsilon>0$, there is a finite $R$ such that 
\begin{equation}\label{eq:wpe}
P_{R}(j)=P_{R}(k)\Longrightarrow d(f(j),f(k))\leq \epsilon.
\end{equation}
Here, $d$ is the metric on the target space. For $f$ with discrete targets, WPE reduces to pattern equivariance (PE), i.e., there exists a finite $R$ such that
\[
P_{R}(j)=P_{R}(k)\Longrightarrow f(j)=f(k).
\]
We consider a finite group $G$ acting on the local operator space at $j$ by $\gamma^g_j(\cdot)=U_j\cdot U_j^\dagger$. We require $\gamma^g_j$ to be WPE in operator norm. The on-site $U_j$ obey $U_j(g)U_j(h)=\nu_j(g,h)U_j (gh)$ with $\nu_j$ in the projective classes $a_j=[\nu_j]\in H^2(G,U(1))$. In addition, throughout our manuscript, we consider symmetric 
Hamiltonian $H=\sum_j h_j $ with uniformly bounded and finite-range interactions.


\section{Obstruction to Gauging}\label{sec:gauge}
In this section, we discuss how the LSM anomaly obstructs gauging a Hamiltonian while keeping the WPE property. We show how this works in $1D$ as an example. Higher dimensional generalizations are straightforward. 
\subsection{Gauss law and obstruction}\label{sec:twist}
Gauging a symmetry described by a finite group $G$ promotes the global symmetry to a gauge redundancy. On a lattice, gauging can be realized through the following steps~\cite{Haegeman_2015,Seifnashri_2024}: (1). Introduce an auxiliary Hilbert space $\mathbb{C}[G]$, with a basis formed by group elements $\{|g\rangle\}$ on each link, and introduce minimal couplings. (2). Define a set of Gauss law operators $\mathcal{G}_j(g)$, which we require to be supported on a star consisting of a physical site and its adjacent links. (3). Construct the commuting projectors $\Pi_j=\frac{1}{|G|}\sum_{g\in G} \mathcal{G}_j(g)$. The physical Hilbert space is given by the common $+1$ eigenspace of all $\Pi_j$'s.

To obtain a consistent gauged theory, several conditions should be satisfied. In particular, the Gauss law operators should satisfy  
\begin{align}\label{eq:gauge_constriant}
  [\mathcal{G}_i(g),\mathcal{G}_j(h)]&=0,  \quad \forall i\neq j\nonumber\\
  \mathcal{G}_j(g)\mathcal{G}_j(h)&=\mathcal{G}_j(gh)
\end{align}
The physical meaning of the first equation is that gauging transformations on different sites should be independent, and the second one comes from the requirement that a physical state should be invariant under gauge transformations. An obstruction to satisfying these two conditions constitutes a gauging obstruction. On a lattice, a gauging transformation should also keep the spatial order, and the LSM anomaly can be understood as a gauging anomaly while keeping the translation symmetry~\cite{Seifnashri_2024}. In aperiodic systems, this requirement means that the map $j\mapsto\Pi_j$ should be WPE. And the obstruction to choosing such a set of projectors gives a natural physical understanding of the LSM anomaly in the aperiodic systems.

\subsection{Gauging obstruction in 1D}
We orient all links to the right and label each link by the site at its right end. Thus, site $j$ lies between links $j$ and $j+1$. Each link carries a copy of $\mathbb{C}[G]$. Let $x,y\in G$ label the basis states on links $j$ and $j+1$, respectively, and let $\psi\in\mathcal{H}_j$ be the spin state at $j$. The Gauss law operator acts as 
\begin{align}
  \mathcal{G}_j(g)|x,\psi,y\rangle= f_j (g;x,y) |xg^{-1},U_j(g)\psi, gy\rangle 
\end{align}
where $f_j(g;x,y)$ is a $U(1)$ phase. If the physical degrees of freedom carry a projective representation, then setting $f_j=1$ causes the Gauss law operator to violate Eq~\eqref{eq:gauge_constriant}. To gauge the symmetry, we should choose $f_j$ to trivialize this phase factor. On the other hand, Eq~\eqref{eq:gauge_constriant} also puts constraints on the form of $f_j$. For three consecutive links $j$, $j+1$, and $j+2$ with basis labels $x,y,z$ and spin states $\psi,\phi$ at sites $j,j+1$, we have 
\begin{align}\label{eq:gauss_commute}
  [\mathcal{G}_j(g),\mathcal{G}_{j+1}(h)]|x,\psi,y,\phi,z\rangle=0
\end{align}
Setting $h=y$ on the shared link $j+1$ gives
\begin{align}\label{eq:phase_factorize}
  \frac{f_j(g;x,y)}{f_j(g;x,e)}=\frac{f_{j+1}(y;y,z)}{f_{j+1}(y;gy,z)}.
\end{align}
Since the right hand side is independent of $x$, we can set $x=e$ on the left hand side, and obtain 
\begin{equation}
  f_j(g;x,y)=f_j(g;x,e)\frac{f_j(g;e,y)}{f_j(g;e,e)}
\end{equation}
The two factors depend separately on the incoming and outgoing links. The Gauss law operator therefore factorizes as
\begin{equation}\label{eq:gauss1d}
  \mathcal{G}_j(g)=R_j(g)\otimes U_j(g)\otimes L_{j+1}(g),
\end{equation}
where
\begin{align*}
 R_j(g)\ket{x}&=f_j(g;x,e)\ket{xg^{-1}},\\
 L_{j+1}(g)\ket{y}&=\frac{f_j(g;e,y)}{f_j(g;e,e)}\ket{gy}.
\end{align*}
The two ends of each link $j$ carry opposite projective charges. We write $b_j=[R_j]=-[L_j]$. At site $j$, the three charges must cancel, giving 
\begin{equation}\label{eq:gauging_obstruction}
  a_j=b_{j+1}-b_j
\end{equation}
Without the spatial constraint, Eq.\eqref{eq:gauging_obstruction} can always be solved recursively on an infinite chain. The obstruction arises from requiring the solution to respect the underlying spatial pattern. To see how the local pattern constraint $b_j$, take a matrix element of $\Pi_j$ on the outgoing link $j+1$. Since $L_{j+1}(g)\ket{e}=\ket{g}$,
\begin{equation}
 {}_{j+1}\langle g|\Pi_j|e\rangle_{j+1}
 =\frac{1}{|G|}R_j(g)\otimes U_j(g).
\end{equation}
This matrix element fixes $R_j(g)$ up to a phase. Its projective class $b_j$ is insensitive to this phase and cannot change under small variations. Thus WPE of $\Pi_j$ implies that $b_j$ is PE. Let \(a=\{a_j\}_{j\in\mathbb Z}\) denote the distribution of projective charges. The obstruction to solving Eq.~\eqref{eq:gauging_obstruction} by a local pattern rule is the class
\begin{equation}
  \eta=[a], \qquad a_j\sim a_j-(b_{j+1}-b_j)=a_j-(\delta b)_j,
\end{equation}
where $\{b_j\}$ is any PE assignment of link charges. Formally, $(\delta b)_j$ is the PE coboundary, and the obstruction is a PE cohomology class in $H_{\mathrm{PE}}^1(T,H^2(G,U(1)))$\cite{Sadun_PE,Sadun_2016}. 
\subsection{Higher-dimensional generalization}\label{sec:buildlinks}
\begin{figure}[ht]
\centering
\includegraphics[width=\columnwidth]{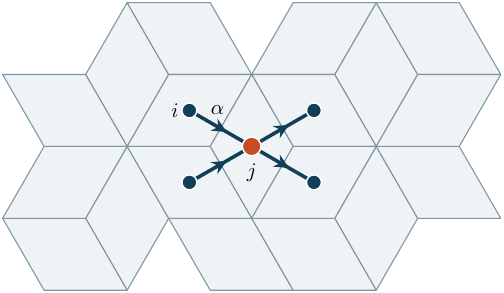}
\caption{The four links incident on site $j$ in a lozenge tiling. Each link connects the centers of two tiles sharing an edge. The link $\alpha$ points from $i$ to $j$.}
\label{fig:lozenge-links}
\end{figure}
Consider a $d$-dimensional tiling with matter living on sites in the center of tiles. A pattern-preserving Gauss law exists
if and only if $[a]=0\in H_{\mathrm{PE}}^d(T,H^2(G,U(1)))$. Suppose the global symmetry writes
\[
 U(g) = \prod_{j\in S} U_j(g).
\]
$U_j(g)$ is a projective representation labeled by $a_j=[\nu_j]\in H^2(G,U(1))$, i.e.,
\[
 U_j(g)U_j(h) = \nu_j(g,h) U_j(gh).
\]
Here $a=(a_j)_{j\in S}\in C_{\mathrm{PE}}^d(T,H^2(G,U(1)))$~\cite{Sadun_PE}. We can always choose a PE orientation of the links by orienting all translates of each link in the same direction~\cite[Sec.~2.1]{Walton_2017}. If $[a]=0$, we can use the local pattern to assign charges $b_\alpha$ to the links so that they cancel the projective charge of each spin. For each distinct charge, fix a normalized cocycle $\nu_\alpha$ with $[\nu_\alpha]=b_\alpha$. On an oriented link $\alpha:i\to j$ (Fig.~\ref{fig:lozenge-links}), site $i$ acts by left multiplication and site $j$ by right multiplication, as in one dimension. Explicitly, we can take
\begin{align*}
 L_\alpha(g)\ket{x}&=\nu_\alpha(g,x)^{-1}\ket{gx},\\
 R_\alpha(g)\ket{x}&=\nu_\alpha(xg^{-1},g)\ket{xg^{-1}}.
\end{align*}
The cocycle identity gives $[L_\alpha(g),R_\alpha(h)]=0$ and opposite projective classes $[R_\alpha]=-[L_\alpha]=b_\alpha$ (see also Ref.~\cite{Kull_2017,Blanik_2025}).

Using the same argument of factoring the Gauss operator in $1D$, following the derivation in Eq~\eqref{eq:gauss_commute} and Eq~\eqref{eq:phase_factorize} we can decompose the phases of Gauss law operators and obtain a factorization. At site $j$, the incoming links carry the right action and the outgoing links the left action,
\[
 \mathcal{G}_j(g)=
 \Bigl(\bigotimes_{\alpha:i\to j} R_\alpha(g)\Bigr)
 \otimes U_j(g)\otimes
 \Bigl(\bigotimes_{\alpha:j\to k} L_\alpha(g)\Bigr).
\]
In one dimension, the incoming and outgoing links at site $j$ are labeled $j$ and $j+1$, respectively, so this reduces to Eq.~\eqref{eq:gauss1d}.
At each site, charge cancellation requires
\begin{equation}\label{eq:linkbalance}
 a_j=\sum_{\alpha:j\to k}b_\alpha-\sum_{\alpha:i\to j}b_\alpha.
\end{equation}
We can then choose the phases of $U_j(g)$ so that $\mathcal{G}_j(g)$ is a linear representation. Conversely, any gauging that preserves the pattern must assign the same charge to links with sufficiently large matching neighborhoods. Since these charges must satisfy Eq.~\eqref{eq:linkbalance} at every site, $[a]=0$.

\section{The LSM constraint in one dimension}\label{sec:lsm}

In one dimension, the link charges in the Gauss law have a direct
interpretation in terms of ground-state entanglement. Consider a Hamiltonian $H$ on an infinite spin chain with
uniformly bounded interactions of finite range. We identify
the finite-dimensional spin spaces on matching tiles.
A state $\omega$ is WPE if, for each fixed window size, the
reduced density matrix is WPE in trace norm as a function of
the window's position. We call a ground state $\omega$ of $H$
\emph{locally unique and gapped}~\cite{tasaki2022liebschultzmattistheoremtopologicalpoint}
if there is a $\Delta>0$ such that every local operator $B$ satisfies
\begin{equation}\label{eq:gap}
 \omega(B^\dagger[H,B])\ge
 \Delta\big(\omega(B^\dagger B)-|\omega(B)|^2\big).
\end{equation}

\emph{Theorem 1.} Let $\omega$ be a $G$-invariant WPE ground state
that is locally unique and gapped. Then there is a finite radius $R$
such that, for all $j<k$,
\begin{equation}\label{eq:theorem}
 P_R(j)=P_R(k)\quad\Longrightarrow\quad \sum_{i=j}^{k-1}a_i=0.
\end{equation}
In particular, $[a]=0$ in $H_{\mathrm{PE}}^1(T,H^2(G,\U))$. Consequently, a nonzero anomaly rules out a \(G\)-invariant, locally unique gapped WPE ground state.

Here we provide a sketch of the proof using Ogata index while leaving a formal technical proof in Appendix~\ref{app:lsm}. To see the origin of this constraint, cut the chain just before
site $j$. The unitaries implementing the symmetry on the left
half-chain form a projective representation of $G$, whose cohomology class
$\sigma_j\in H^2(G,\U)$ is the Ogata index~\cite{OgataSplit_2021,Ogata_2021}.
For a product of nearest-neighbor spin-$1/2$ singlets with
$G=\Z_2^x\times\Z_2^z$, for example, $\sigma_j$ simply records
whether the cut crosses a singlet. In general, moving the cut to the
right by one site adds spin $j$ to the left half-chain. The index changes
by the projective charge of that spin~\cite[Lemma~8]{Ogata_2021},
\begin{equation}\label{eq:transport}
 \sigma_{j+1}-\sigma_j=a_j.
\end{equation}
This is exactly the charge balance required by the Gauss law for $b_j=\sigma_j$.
The key question is why a finite patch around the cut should fix
an index defined on an entire half-chain. Imagine applying a
symmetry transformation only to the left half. Since the ground state
is symmetric, neither half can detect this symmetry transformation on its own.
Only correlations across the cut can change. The gap allows us
to reproduce the rotated state by acting within a distance $r$
of the cut, with an error exponentially small in $r$, uniformly
in the cut position. As the matching radius grows, WPE makes the
states and symmetry actions near the two cuts arbitrarily close
on any fixed window. In the limit, the two local preparations
of a given symmetry transformation yield the same vector up to a phase.
Such phases leave the projective class unchanged. Since $H^2(G,\U)$ is finite,
the indices must already agree at a sufficiently large matching
radius (see Appendix~\ref{app:lsm}). Thus the link charges are PE, and
summing Eq.~\eqref{eq:transport} between matching cuts gives $\sum_{i=j}^{k-1}a_i=\sigma_k-\sigma_j=0$. 

\section{Computing the anomaly index}\label{sec:compute}
In any dimension, we have shown that the LSM anomaly index $\eta=[a]\in H_{\mathrm{PE}}^d(T,H^2(G,\U))$, measures the obstruction to gauging $G$ while
preserving the spatial pattern. We are particularly interested in a general class of tilings generated by substitution rules that provide a natural real-space renormalization picture. In this case, the computation of $\eta$ can be greatly simplified. The idea is to track the total projective charge of successively larger supertiles. 

Consider a substitution $\sigma$ on $N$ tile types $t_1,\ldots,t_N$.
Assign a charge $a_i^{(0)}$ to each tile of type $t_i$ and denote
the total charge of $\sigma^n(t_i)$ by $a_i^{(n)}$.
If $\sigma(t_i)$ contains $A_{ij}$ copies of $t_j$, then
$\sigma^{n+1}(t_i)$ is built from $A_{ij}$ copies of
$\sigma^n(t_j)$ for each $j$. Adding their charges gives the
real-space renormalization rule
\begin{equation}\label{eq:chargeflow}
 a_i^{(n+1)}=\sum_j A_{ij}a_j^{(n)},\qquad
 \mathbf a^{(n+1)}=A\mathbf a^{(n)}.
\end{equation}
Since $H^2(G,\U)$ is finite, the flow reaches a fixed point or a
limit cycle. For a broad class of tilings, this flow determines the
anomaly index. Examples include aperiodic chains with the following
two properties: After a fixed number of substitution steps, every
supertile contains all tile types (the substitution is \emph{primitive}),
and all supertiles begin with the same tile
type~\cite[Sec.~4.3]{BalchinRust_2017}. For both the Fibonacci and
period-doubling chains below, two steps suffice. For a Cartesian product of chains, it suffices to check these
conditions separately along each direction~\cite[Theorem~3.15]{Hatcher_2002}.

Under these conditions, the renormalization flow classifies LSM anomalies.
Two microscopic charge assignments can represent the same class
only if their charge vectors coincide after the same number
of renormalization steps. Vectors starting at different points on a cycle
remain distinct at every generation. Thus each
fixed point labels one class, and a limit cycle of period $p$
labels $p$ distinct classes. In particular, the anomaly
vanishes precisely when the charge vector flows to zero. 
We show three examples below.

\subsection{Fibonacci}\label{sec:fib}
The Fibonacci tiling is generated by the substitution rule~\cite[Example~6]{BargeDiamond_2008} $\sigma: \mathsf{L}\mapsto\mathsf{LS}$, $\mathsf{S}\mapsto\mathsf{L}$. The corresponding substitution matrix is
\[
 A=\begin{pmatrix}1&1\\1&0\end{pmatrix}.
\]

With one spin-$1/2$ per site and $G=\Z_2^x\times\Z_2^z$, each
tile carries charge $1$ in $\Z_2$. Starting from $\mathbf a^{(0)}=(1,1)^T$,
Eq.~\eqref{eq:chargeflow} gives
\[
 \binom{1}{1}\longmapsto\binom{0}{1}
 \longmapsto\binom{1}{0}\longmapsto\binom{1}{1}.
\]
The flow never reaches zero, so the anomaly is nontrivial.
The three points on this cycle remain distinct at every common
generation. Together with the zero fixed point, they give the four
classes of $H^1_{\mathrm{PE}}(T_{\mathrm{Fib}},\Z_2)\cong\Z_2\oplus\Z_2$. As a consequence, Theorem~1 rules out a symmetric, locally unique gapped WPE ground state on the Fibonacci chain (see also Refs.~\cite{LiuMaSun_2026,Zhang_2026}).


\subsection{Two-dimensional Fibonacci product tiling}
Take the Cartesian product $T=T_{\mathrm{Fib}}\times T_{\mathrm{Fib}}$
of two Fibonacci chains~\cite{BaakeGaehlerMazac_2022}.
Let $M_{ij}$ be the charge at the center of the rectangle
$t_i\times t_j$, with rows and columns ordered as
$(\mathsf L,\mathsf S)$. By the K\"unneth formula applied to the
finite approximants~\cite[Theorem~3.15]{Hatcher_2002},
\[
 H^2_{\mathrm{PE}}(T,\Z_2)
 \cong H^1_{\mathrm{PE}}(T_{\mathrm{Fib}},\Z_2)^{\otimes 2}
 \cong \Z_2^4.
\]
The four rectangle indicators form a basis.
Substituting along both axes sends $M\mapsto AMA^T$ modulo two,
with $A$ the Fibonacci matrix. The 16 matrices split into four
fixed points and four three-cycles. One spin-$1/2$ per rectangle gives
\[
 \begin{pmatrix}1&1\\1&1\end{pmatrix}
 \mapsto\begin{pmatrix}0&0\\0&1\end{pmatrix}
 \mapsto\begin{pmatrix}1&0\\0&0\end{pmatrix}
 \mapsto\begin{pmatrix}1&1\\1&1\end{pmatrix}.
\]
The index is nonzero, so $G$ cannot be gauged while preserving the
pattern. Placing spin-$1/2$ only on the two nonsquare tile types
instead gives a nonzero fixed point.

\subsection{Period doubling}
The period doubling tiling is generated by the substitution rule $\sigma: \mathsf{L}\mapsto\mathsf{LS}$, $\mathsf{S}\mapsto\mathsf{LL}$, with the substitution matrix
\[
 A=\begin{pmatrix}1&1\\2&0\end{pmatrix}.
\]
With the same spin and symmetry on every site, one step gives
\[
 A\binom{1}{1}=\binom{0}{0}\pmod{2}.
\]
Each supertile contains two spins whose projective charges cancel,
so the anomaly vanishes. The other two initial vectors flow to the
same nonzero fixed point,
\[
 \binom{0}{1}\longmapsto\binom{1}{0}\longmapsto\binom{1}{0}.
\]
Thus $H^1_{\mathrm{PE}}(T_{\mathrm{pd}},\Z_2)\cong\Z_2$.

\section{Discussion and outlook}\label{sec:discussion}

Our results establish that aperiodic spatial order can impose robust constraints on quantum many-body ground states even in the complete absence of translation symmetry. In particular, we have established that for aperiodic tilings in any dimension, the LSM anomaly $[a]\in H_{\mathrm{PE}}^d(T,H^2 (G,\U))$
is the obstruction to gauging $G$ while preserving the spatial pattern.
In one dimension, we rigorously prove that a nonzero $[a]$ rules out a $G$-invariant, locally
unique and gapped WPE ground state. For a class of substitution tilings,
we compute the anomaly index by tracking the flow of projective charges
to fixed points or limit cycles under real-space renormalization. LSM anomalies have played an important role in understanding quantum phases and phase transitions in crystalline systems. Likewise, our results provide the counterpart for aperiodic systems. In the future,  it is promising to explore how the anomalies identified here manifest themselves in the phase diagrams and critical behavior of microscopic models of aperiodic quantum systems, which may lead to the discovery of novel gapless phases and unconventional quantum critical points.
\\

\emph{Note added.---}  In a concurrent work, Zhang~\cite{Zhang_2026} related the same cohomology class to symmetric gappability in quasicrystalline magnets, while we identify it as an obstruction to pattern-preserving gauging and develop a real-space renormalization approach to compute it.

\begin{acknowledgments}
We thank Liujun Zou for helpful discussions. This work was supported by Beijing Natural Science Foundation (JR26003) and a startup grant from IOP-CAS. We used large language models to assist with mathematical derivations, and manuscript preparation. 
\end{acknowledgments}
\appendix

\section{Proof of Theorem~1}\label{app:lsm}

We show that a finite patch around the cut fixes the half-chain
index $\sigma_j$. Let $\Gamma_j^g$ act by $\gamma_i^g$ on sites $i<j$
and trivially on sites $i\ge j$. By Eq.~\eqref{eq:gap},
$\omega$ is pure and has the split property (see Sec.~2.3 and
Corollary~4.7 of Ref.~\cite{drc}). In the ground-state representation
with vector $\ket{\Omega}$, the half-chain symmetry is implemented
by a unitary $V_j(g)$ with
\begin{equation}\label{eq:edge}
 V_j(g)V_j(h)=\beta_j(g,h)V_j(gh),\qquad
 \sigma_j=[\beta_j].
\end{equation}
Irreducibility fixes $V_j(g)$ up to a phase. Rephasing it changes
$\beta_j$ only by a coboundary. Since $V_j(g)U_j(g)$ implements
$\Gamma_{j+1}^g$, it agrees with $V_{j+1}(g)$ up to a phase.
Its multiplier is $\beta_j(g,h)\nu_j(g,h)$, which gives
Eq.~\eqref{eq:transport}.

We first show that the rotated state
$\omega_j^g=\omega\circ(\Gamma_j^g)^{-1}$ can be prepared by
a unitary localized near the cut. Let $L$ and $R$ be the two
tails outside $[j-r,j+r-1]$. By $G$ invariance, $\omega_j^g$
and $\omega$ have identical marginals on $L$ and $R$.
Theorem~4.6 of Ref.~\cite{drc} (see also Ref.~\cite{Sopenko_2024}) gives
\[
 \big\|\omega|_{L\cup R}-\omega|_L\otimes\omega|_R\big\|
 \le C_0 e^{-\mu_0 r}
\]
uniformly in $j$. Since the product of the marginals is invariant
under $\Gamma_j^g$, the same bound holds for $\omega_j^g$.
The two states thus differ by at most $2C_0e^{-\mu_0 r}$ outside
the window.

Together with the uniform Schmidt tail bound of Proposition~4.2
of Ref.~\cite{drc}, these estimates allow us to apply Theorem~5.4
and Lemma~3.1 of that reference. They give a quasi-local unitary
$W_j(g)$ that prepares $\omega_j^g$ and unitary approximants
$W_{j,r}(g)$ supported on $[j-r,j+r-1]$. By irreducibility we
can fix the phase of $W_j(g)$ so that
\begin{align}
 &W_j(g)\ket{\Omega}=V_j(g)\ket{\Omega},\nonumber\\
 &\|W_j(g)-W_{j,r}(g)\|\le C e^{-\mu r},
 \label{eq:approx_localsym}
\end{align}
where $C,\mu>0$ are independent of $j$ and $g$.
Suppressing $j$ and using $V(g)A=\Gamma^g(A)V(g)$, we find
\begin{align*}
 \Gamma^g(W(h))W(g)\ket{\Omega}
 &=V(g)V(h)\ket{\Omega}\\
 &=\beta(g,h)W(gh)\ket{\Omega}.
\end{align*}
The multiplier can therefore be expressed as
\begin{equation}\label{eq:ogata_local}
 \beta(g,h)=\omega\!\left(W(gh)^\dagger\Gamma^g(W(h))W(g)\right).
\end{equation}

The unitaries $W_j(g)$ need not themselves be WPE. To compare
their multipliers, suppose there are cuts $i_n,j_n$ with
$P_n(i_n)=P_n(j_n)$ but $\sigma_{i_n}\ne\sigma_{j_n}$.
By finite local complexity and the finiteness of $H^2(G,\U)$,
we may pass to a subsequence on which the patches converge
locally and the two indices take fixed, distinct values $s_i,s_j$.
Centering the chain at either cut, we can now identify the spin
spaces on each fixed window for all sufficiently large $n$.
WPE gives common limits for the reduced density matrices and
on-site symmetry actions on each window. The density matrices
remain consistent under partial traces and define a $G$-invariant
state $\omega_\infty$ with half-chain action $\Gamma_\infty^g$.

To pass the gap inequality to the limit, it suffices to consider
the interactions translated to $i_n$ alone. Uniform boundedness
and finite local dimension give a further diagonal subsequence
along which every interaction term converges in norm. Only
finitely many terms enter $[H,B]$ for each local $B$ because the
interaction range is fixed. Hence $\omega_\infty$ satisfies
Eq.~\eqref{eq:gap} for the limiting interaction with the same
$\Delta$, without any WPE assumption on the interactions.
In particular, $\omega_\infty$ is pure and split. Let
$V_\infty(g)$ implement $\Gamma_\infty^g$ with multiplier
$\beta_\infty$.

For $p=i,j$, compactness of the unitary group on each finite
window gives a common diagonal subsequence along which
$W_{p_n,r}(g)$ converges in norm to $W_r^{(p)}(g)$ for every
$r$ and $g$. Equation~\eqref{eq:approx_localsym} implies
\[
 \|W_r^{(p)}(g)-W_s^{(p)}(g)\|
 \le C(e^{-\mu r}+e^{-\mu s}),
\]
so the norm limit $W^{(p)}(g)$ exists as $r\to\infty$.

At either cut, replacing $W$ by $W_r$ changes
$\omega(W^\dagger O W)$ by at most $2Ce^{-\mu r}\|O\|$
for any local $O$. Taking $n\to\infty$ at fixed $r$ and then
$r\to\infty$ gives
\[
 \omega_\infty\!\left(W^{(p)}(g)^\dagger O W^{(p)}(g)\right)
 =\omega_\infty\!\left((\Gamma_\infty^g)^{-1}(O)\right).
\]
In the irreducible representation of $\omega_\infty$, local
observables are weakly dense in all bounded operators. The two
vectors thus agree up to a phase $z_p(g)\in\U$,
\begin{equation}\label{eq:rotatedray}
 W^{(p)}(g)\ket{\Omega_\infty}
 =z_p(g)V_\infty(g)\ket{\Omega_\infty}.
\end{equation}
Truncating the three unitaries in Eq.~\eqref{eq:ogata_local}
introduces an error of at most $3Ce^{-\mu r}$. Taking the limits
in the same order gives Eq.~\eqref{eq:ogata_local} with
$W^{(p)}$, $\omega_\infty$ and $\Gamma_\infty^g$. By
Eq.~\eqref{eq:rotatedray}, rephasing $W^{(p)}(g)$ by
$z_p(g)^{-1}$ gives the multiplier $\beta_\infty$. Restoring
the phases yields
\begin{equation}\label{eq:limitclass}
 \lim_{n\to\infty}\beta_{p_n}(g,h)
 =\frac{z_p(g)z_p(h)}{z_p(gh)}\,\beta_\infty(g,h).
\end{equation}
The phase factor is a coboundary. Each cohomology class is
closed in the space of cocycles since it is the orbit of the
compact rephasing group $\U^{|G|}$. Thus
$s_i=[\beta_\infty]=s_j$, a contradiction. 

It follows that $\sigma_j$ is PE. Equation~\eqref{eq:transport}
then gives $a=\delta\sigma$, and summing it between matching
cuts proves Eq.~\eqref{eq:theorem}. For a related argument, see also Lemmas C.1 and C.2 of Ref.\cite{Zhang_2026}.

\let\apsbibfont\bibfont
\renewcommand{\bibfont}{\apsbibfont\interlinepenalty=10000\relax}
\bibliography{anomaly}
\end{document}